\documentclass[11pt,a4paper]{article}

\usepackage[margin=1in]{geometry}
\usepackage{amsmath,amssymb}
\usepackage{graphicx}
\usepackage{natbib}
\usepackage{authblk}
\usepackage[figuresright]{rotating}

\title{A cyber-physical platform for aeroelastic system evaluation and its application to rigid inverted flags}

\author[1]{Winthrop Townsend}
\author[1]{Cecilia Huertas-Cerdeira}

\affil[1]{Department of Mechanical Engineering,
University of Maryland, College Park, MD 20742, USA}

\date{}

\begin{document}

\maketitle

\begin{abstract}

The characterization, data-driven modeling and optimization of aeroelastic systems require evaluation of their dynamics for large parametric spaces, but obtaining comprehensive datasets of such systems is challenging both numerically and experimentally. This work develops a cyber-physical platform that enables fast evaluation of the two-way coupled fluid-structure interactions of a torsional-spring-mounted plate for a wide range of non-linear parameters without requiring modification of experimental hardware. The platform is used to evaluate the dynamics of a rigid inverted flag  -- a promising aeroelastic configuration for wind energy harvesting. The complete resulting flow-excited dynamics are thoroughly validated with novel experiments performed on a matching fully-physical system. The effect of introducing electromechanical hardware is characterized and mitigated via negative cyber-physical damping. The cyber-physical platform is shown to be capable of replicating both static and dynamic aeroelastic instabilities, limit cycle oscillations, and chaotic dynamics. Experimentally measured flag dynamics are analyzed in detail, showing the same main dynamical regimes as lower Reynolds number numerical simulations but highlighting several discrepancies, including differing asymmetric and chaotic states and increased oscillation amplitudes. The platform is then leveraged to obtain an extensive dataset of flow-excited system dynamics for complex non-linear structural behaviors. The ability to rapidly and accurately evaluate these dynamics will significantly facilitate the application of data-driven techniques to model, optimize and control many aeroelastic systems. 

\end{abstract}

\section{Introduction}
\label{sec1}

Recent advances in machine learning have renewed interest in the development of data-driven reduced-order models of aeroelastic systems and their associated flow mechanics \citep{bib18,kou2021}. These models are useful in a wide range of applications. They have been leveraged, for example, to implement model-predictive control in aircraft wings during aggressive maneuvers \citep{Hickner2022}, to control morphing-wing wind energy harvesters over multiple regimes \citep{Fonzi2020}, to predict limit-cycle oscillation and flutter in transonic flight \citep{Zhang2016} and to optimize non-linear energy sinks for flap control surfaces \citep{GarciaPerez2022}. However, the development of data-driven models requires the availability of large datasets of system dynamics. Similarly, the optimization of aeroelastic systems and the exploration of the physical principles underlying their behavior require evaluating their dynamics for large numbers of parameter combinations. 

Aeroelastic systems are governed by highly nonlinear and tightly coupled fluid and structural mechanics and involve large parametric spaces, making a comprehensive evaluation of their dynamics challenging. Difficulties arise in both the numerical and the experimental evaluation of the dynamics. Numerical simulations are computationally intensive and, as a result, are limited to low Reynolds number flows (Re~100-1000). By contrast, most aeroelastic systems of interest have $Re>10^4$. Relevant fluid phenomena, such as vortex formation and shedding, are highly dependent on Reynolds number, and numerical simulations that cannot accurately reproduce these phenomena can fail to adequately capture the aeroelastic system's behavior. Experimental evaluation of the dynamics can overcome this limitation. But experimentally changing structural parameters typically requires building multiple models, resulting in high costs and limiting the size of the parameter space that can be explored. 
  
 Historically, the main experimental approach that has been followed to generate reduced order models of aeroelastic systems has been the use of prescribed motion experiments (\cite{bib17}), which have been leveraged to develop quasi-steady (\cite{bib19}) and neural network-based (\cite{bib16}) reduced-order models of the aerodynamics that are then combined with the structural mechanics. However, this approach negates the two-way coupling between fluid and structure. The simple oscillatory trajectories used in prescribed motion experiments are not necessarily representative of aeroelastic system responses. Many systems display complex response motions, such as chaotic behaviors, that are difficult to define deterministically and even more challenging to predict a priori. 

\begin{figure} 
\makebox[\textwidth]{
\includegraphics[scale=0.4]{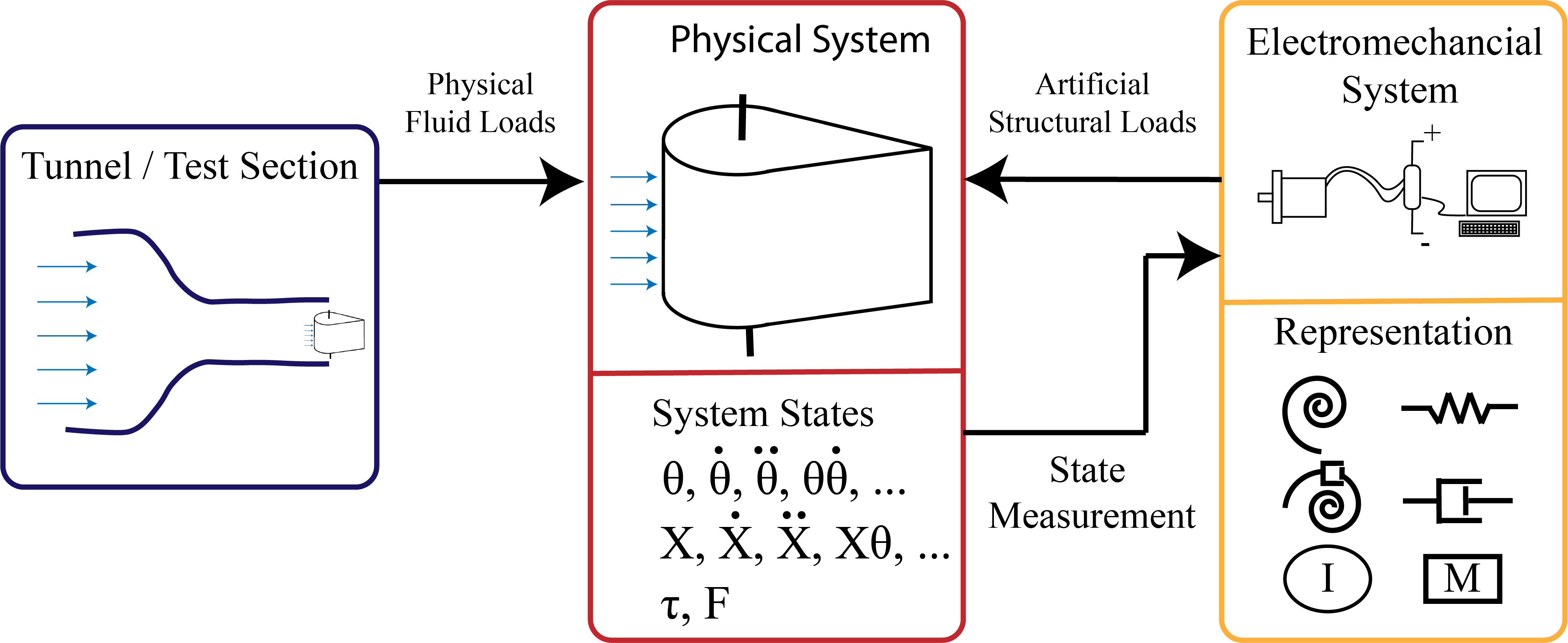}
}
\caption{General cyber-physical aeroelastic experimental architecture showing physically imposed fluid loads and artificially imposed structural loads.}
\label{fig:ucparch}
\end{figure}

 Instead, a recent alternative is the use of cyber-physical experimental platforms to evaluate the system's dynamics. In these platforms, the structural loads are typically calculated in real time as a function of system states and imposed with electromechanical hardware, while fluid loads are imposed physically in a wind or water tunnel as highlighted in Figure \ref{fig:ucparch}. This architecture enables fast and inexpensive characterization of system dynamics for a wide range of parameters, which can then be leveraged for data-driven modeling and optimization.

Cyber-physical systems have not yet been widely adopted in fluid mechanics, but there are a handful of examples of existing cyber-physical aeroelastic platforms in the literature. \cite{bib20} and \cite{bib2} developed platforms to study the vortex-induced vibrations (VIV) of a cylinder oscillating in a water cross-flow. The oscillation amplitudes of the latter showed reasonable agreement with classical VIV amplitude response data. \cite{Lee2011} developed a similar platform to evaluate the energy harvesting capabilities of a VIV-based aeroelastic harvester, with the resulting oscillation amplitudes showing good agreement with in-house experiments on a fully physical system.  

The above platforms used water as working fluid. In air, higher oscillation frequencies introduce strict speed and timing constraints for electromechanical hardware, while lower relative fluid forces result in higher sensitivity to structural damping. This makes air-based cyber-physical architectures challenging to implement, and the number of such platforms remains limited. The main example is the platform developed at Brown University \citep{bib1}, consisting of an airfoil that has a pitching degree of freedom around its mid chord. The platform was used to investigate the bifurcations and limit-cycle oscillations of the airfoil \citep{bib1}, the vortex formation and shedding process \citep{Onoue2016}, the effect of inertia \citep{bib3} and the effect of sweep and force partitioning \citep{Zhu2023}. \cite{Fagley2016} developed a platform with the same configuration but equipped with a flexible airfoil, enabling investigations into coupled-mode flutter.

Surprisingly, no air-based cyber-physical platform has been validated against a fully-physical system thus far, while validation in water has been limited to comparing oscillation amplitudes for periodic orbits as described above. Transient and non-periodic behaviors, which are important when developing data-driven models of the dynamical system, have not been considered for either case. As a result, there has been no complete demonstration of the ability of cyber-physical aeroelastic platforms, and particularly air-based platforms, to recreate the complex dynamics of a system with real-world physical properties, and the use of such platforms has remained a contentious topic in the literature.

\subsection{\textit{Contributions}}

In this work, we develop a new cyber-physical platform to emulate the dynamics of a rigid inverted flag aeroelastic system oscillating in air. The system consists of a rigid plate, or flag, with a torsional degree of freedom at its trailing edge (Figure \ref{fig:Cybarch}a) . The work introduces the following main contributions:

\begin{enumerate}
    \item Application to rigid inverted flag. As will be discussed in more detail in section \ref{IFs}, the inverted flag undergoes complex dynamics when subjected to a flow, including a static divergence instability, quasi-steady limit cycle oscillations, vortex induced vibrations, chaotic dynamics and buffeting. No cyber-physical platform has been shown to replicate many of these behaviors before. Divergence instabilities and chaotic dynamics are particularly difficult to capture due to their strong sensitivity to damping and cogging-associated forces.
    \item Validation. The cyber-physical platform is thoroughly characterized, and structural parameters are set to match those of a fully-physical system in order to perform a direct, like-to-like comparison. Negative cyber-physical damping is used to compensate for the presence of the cyber-physical hardware. In addition to the amplitude of oscillation, the frequency and phase portraits of physical and cyber-physical systems are fully compared for both periodic and non-periodic dynamics.
    
    \item Database. Previous cyber-physical aeroelastic platforms have been used to perform punctual studies, but they have not been leveraged to obtain large databases that can be used for data-driven modeling, analysis and optimization. Here, the platform is used to obtain a large database containing the kinematics of rigid inverted flags spanning more than 1100 combinations of linear and non-linear structural stiffnesses, linear-proportional and Coulomb damping values, and flow speeds. The database has been made publicly available to support research efforts into data-driven techniques for aeroelastic systems \citep{Townsend2026}.
    \item Flag dynamics. The dynamics of the rigid inverted flag with linear stiffness have been numerically investigated by \citep{bib4}. But no experimental investigations have been previously performed. The experimental measurements presented here provide new insights into the behavior of rigid inverted flags in high Reynolds number flow, and an effort is dedicated to describing the rigid flag's dynamics and differences with low Re numerical results.

\end{enumerate}

\subsection{\textit{Inverted flags}} \label{IFs}

Rigid inverted flags are the logical evolution of their flexible counterpart -- the flexible inverted flag -- which has been thoroughly studied in the literature. The main qualitative dynamics are similar between both systems and findings on flexible inverted flags are briefly described for reference here. Flexible inverted flags consist of a flexible plate that is clamped at its trailing edge and free to move at its leading edge (Figure \ref{fig:Cybarch}a). When a flow impinges on the free end, three main regimes appear with increasing flow speed \citep{bib7}. Initially, the flag remains straight, undergoing small-amplitude oscillations around its zero deflection position. At a critical flow speed, the flag becomes unstable through a static divergence instability. The deflection of the flag produces flow separation and large-amplitude oscillations, or flapping, begin. The flapping of the flag has been shown to be a vortex-induced vibration for heavy fluid loading, i.e. light flags \citep{bib5}. In light fluid loading (i.e. heavy flags) there are two main hypotheses: that heavy flag flapping is an example of non-traditional VIV where the structure locks-in with shedding subharmonics (\cite{bib6,bib4}), and that heavy flag flapping is an example of a self-excitation (\cite{bib8, bib9}). As flow speed is further increased, the flag enters the deflected regime, where it oscillates with smaller amplitude around a large deflection equilibrium. Oscillations are caused by a bluff body wake instability \citep{bib6}. Bi-stability occurs in both transitions between straight and flapping and flapping and deflected regimes \citep{bib7}. In the latter transition, there is a small range of flow speeds for which a fourth regime can occur -- chaotic dynamics -- where the flag will intermittently switch between large amplitude oscillations and one sided oscillations \citep{bib5}. 

From an application standpoint, large-amplitude flapping is the regime of most interest. Inverted flags can be used for two main purposes: (i) to harvest wind energy for low power devices such as remote sensors \citep{Orrego2017} and (ii) for heat transfer enhancement in heat exchangers \citep{Park2016,Zhong2022}. In both applications, structural fatigue is a major concern due to large cyclic strains. Piezoelectric materials, used for energy harvesting, are particularly sensitive to fatigue and also suffer from low energy conversion efficiency \citep{bib21,Orrego2017}. The simplest solution to these limitations is the use of a rigid inverted flag. In this new configuration, the flag is fully rigid and flexibility is concentrated on a torsional spring located at the trailing edge, allowing for lower peak strains and making the system compatible with electromechanical generators placed at the torsional degree of freedom.

The rigid inverted flag has been numerically studied by \cite{bib4}, who showed it presents similar qualitative behavior to that of the flexible inverted flag, with the main dynamical regimes described above persisting in the rigid flag system. The main difference between both was found to be the presence of multiple distinct chaotic regimes driven by the interaction of different unstable periodic states. \cite{bib4} also defined the non-dimensional parameters governing the behavior of the rigid inverted flag, which are equivalent to those of the flexible flag: the non-dimensional flow speed, $\kappa$, the aspect ratio, \textit{AR}, the mass ratio, $\mu$, and the Reynolds number, \textit{Re}. They are defined as follows:

\begin{equation}
 \kappa \, =  \, \frac{\rho U^{2} L^{2} H}{K_{\theta}} \quad ,  \quad \textit{AR} \, =  \, \frac{H}{L}  \quad ,  \quad  \mu \, =  \, \frac{\rho L}{\rho_{s} h} \quad , \quad \textit{Re} \, =  \, \frac{U L}{\nu} 
\label{Eq7}
\end{equation}

Where $\rho$ is the fluid density, $U$ the free-stream velocity, $L$ the flag length, $H$ the flag height, $K_\theta$ the torsional stiffness, $\rho_s$ the plate density, $h$ the plate thickness, and $\nu$ the kinematic viscosity. These non-dimensional parameters will be used throughout this work to characterize the flag's behavior. In addition to these parameters, structural damping plays an important role on flag dynamics, but was not considered by \cite{bib4}. It is of outsized importance when working with cyber-physical systems and will be more thoroughly considered here.

\section{Experimental Setup} \label{sec2}

\begin{figure}
\makebox[\textwidth]{
\includegraphics[scale=0.32]{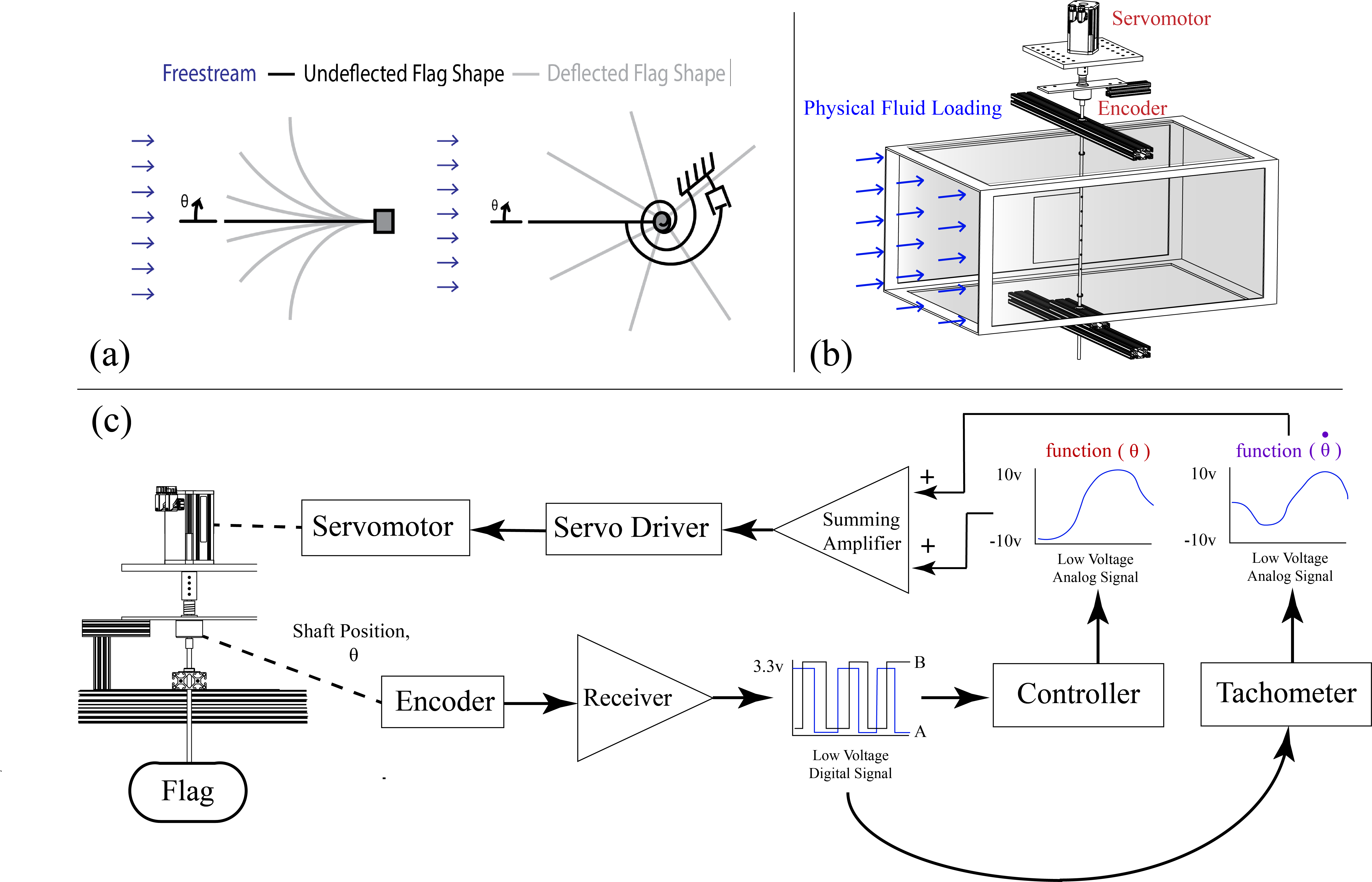}
}
\caption{(a) Flexible (left) and rigid (right) inverted flag configurations. (b) Cyber-Physical hardware installed in wind tunnel. (c) Electromechanical control loop signaling architecture}
\label{fig:Cybarch}
\end{figure}

The current cyber-physical experimental platform was developed around the rigid inverted flag aeroelastic system (Figure \ref{fig:Cybarch}a), consisting of a rigid flat plate with a torsional degree of freedom at its trailing edge. System responses result from a combination of physical aerodynamic loads on the plate and structural loads electromechanically imposed at the trailing edge. At this edge, a system of sensors, controllers, drivers, and actuators measure system kinematics and apply reactionary torques, in real time, representative of the absent torsional element (i.e. spring-mass-damper). The cyber-physical system's capabilities include mimicking passive linear and nonlinear spring designs with variable linear-proportional and Coulomb damping properties.

The electromechanical signaling architecture responsible for the structural loading is detailed in Figure~\ref{fig:Cybarch}c. An incremental rotary encoder (GHH60 series, Calt, inc.) is located at servomotor level on the trailing edge's rotational axis and measures flag rotational position with a resolution of $0.09^{\circ}$. It sends a low-voltage digital signal to a microcontroller (Portenta H7, Arduino) that actively monitors flag position and calculates the restoring force of the set spring stiffness. Simultaneously and in parallel, a tachometer circuit probes the encoder outputs to obtain velocity and generate an analog signal proportional to the corresponding damping force. The tachometer consists of an in-house built frequency-to-voltage conversion circuit, which allows precise tuning of filter and phase delay parameters. The stiffness and damping torque signals are combined to create a single input for the servo driver proportional to the desired cyber-physical torque setpoint. The servo driver (PACHP-AK-400/20, Infranor, SAS.) takes the combined low-voltage analog signal and drives an AC servomotor (FP0609.000016.00, Mavilor Motors, S.A.U.) to the nominally defined current setpoint. In order to replicate static instabilities, special care had to be put into the selection of the servomotor. The selected servomotor is coggless, eliminating cogging forces that can produce increased stability at certain fixed points. More details on hardware selection and static stability are included in \ref{divsen}. Driver switching frequency and current loop sampling rates are 16 and 32 kHz, respectively. Driver bandwidth (3 kHz) significantly exceeds system oscillations ($\mathcal{O}(5)$ Hz). A 2 kHz, 3rd order, low-pass current command filter reduces the effects of driver input noise. All encoder signals pass through RS-422 receivers (MAX490, Maxim Integrated Products, inc.) mitigating 16 kHz common mode noise. Lastly, the encoder index channel ensures the electronic and physical system positions agree to within $\pm0.5^{\circ}$. This architecture results in precisely-timed and accurate cyber-physical structural torques.

Flow-excited aeroelastic experiments were performed in a low-speed wind tunnel with test section dimensions of 50 cm x 70 cm x 115 cm. The uniform free-stream velocity U ranged from 12 to 24 $m \cdot s^{-1}$, corresponding to Reynolds numbers $\mathcal{O}(10^{5})$. The flag was constructed from a 23.2 cm x 18.6 cm x 0.16 cm aluminum plate resulting in an aspect ratio of 1.25 and system mass ratio of $\mathcal{O}(10^{-2})$. With an aspect ratio near unity, 3-D flow effects are anticipated. Additionally, the system mass ratio implies that this setup would likely be classified as a heavy flag system (light fluid loading). The flag alignment in the wind tunnel and coupling to cyber-physical hardware is detailed in Figure~\ref{fig:Cybarch}b.  

The main parameter measured in the experiments was the flag deflection angle $\theta(t)$, as defined in Figure~\ref{fig:Cybarch}a, as a function of time. Measurements were performed using a high-speed camera (Phantom V641, Vision Research, inc.) and MATLAB edge tracking algorithm (Mathworks, inc.). Frame rates ranged from 30 to 300 Hz depending on the nature of the measurement. Optical access limitations required tilting the camera image plane from the Figure~\ref{fig:Cybarch}a orientation by $\approx45^{\circ}$. Calibration images were collected for flag positions spanning $\pm165^{\circ}$ and mapped to independently measured system deflections. While optical measurements were the primary method of data acquisition, the deflection angle derived from the rotary encoder was used to supplement the data. Both methods generally provided indistinguishable results.

\section{System Identification and Spring-Damper Validation} \label{chartes}

Rigorous characterization of the structural cyber-physical element was first performed without flow in order to validate the electromechanical system's performance. The objective is to: (i)  verify that the cyber-physical setup behaves like the structural element it is emulating (mass-spring-damper), (ii) identify unknown system parameters (the constants characterizing the physical damping from bearings and electromechanical hardware), and (iii) verify that setting a given constant in software will result in the correct constant in the physical system. Characterization was performed by recovering ringdown responses for a diverse set of prescribed stiffness and damping configurations and comparing response trajectories with a theoretical model of the system to identify physical properties.

\subsection{\textit{Theoretical Framework}} \label{Hard}

Rigid inverted flag dynamics can be represented by the second-order, nonlinear, single-degree-of-freedom model of Equation \ref{Eq1}. Coefficients with subscript p represent physically sourced terms while coefficients with subscript cp represent cyber-physical terms defined in software. All physically sourced terms are positive, while terms defined in software can take on positive or negative values. In the absence of fluid loading, the moment on the right hand side of Equation \ref{Eq1} is equal to zero. 

\begin{equation}
I_{\theta p} \, \ddot{\theta} \, + \,( b_{1p} + b_{1cp}) \, \dot{\theta} \, + \, ( b_{2p} + b_{2cp}) \, sign(\dot{\theta}) \, + \, K_{\theta cp} \, \theta =\ M \ = \ 0
\label{Eq1}
\vspace{0.15cm}
\end{equation}

\begin{equation}
 b_{1} \ = \,( b_{1p} + b_{1cp}), \ \ \ \ \ \ \  \ b_{2} \ = \  (b_{2p} + b_{2cp})
\label{Eq2}
\vspace{0.15cm}
\end{equation}

System identification is required ($\S$\ref{meth}) to estimate physical damping constants, $b_{1p}$ and $b_{2p}$. All other parameters are defined nominally. Inertia, $I_{\theta p}$, was calculated from a combination of component geometry, material properties and component datasheets. Stiffness, $K_{\theta cp}$, is set within controller software. Cyber-physical damping constants, $b_{1cp}$ and $b_{2cp}$, are set manually within the amplifier circuitry.

\subsubsection{Physical Damping Estimation} \label{meth}

\begin{figure}
\centering
\includegraphics[scale=0.6]{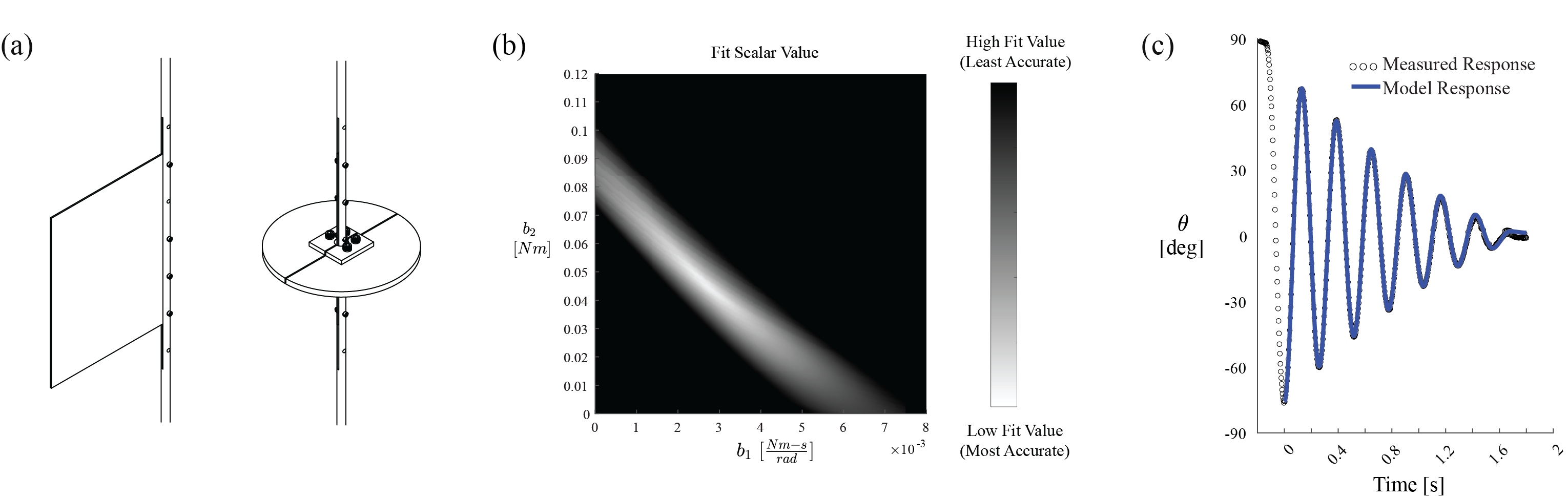}
\caption{System identification. (a) Flag and disc with equivalent inertia. (b) Model fit accuracy over the feasible damping parameter space for the $K_{\theta cp} \approx 1.53 \ \frac{Nm}{rad}$ cyber-physical system configuration. Fit scalar values are represented by different color tones. The lighter tones represent lower (more accurate) fit values and the darker tones represent higher (less accurate) fit values. (c) Comparison of experimental ringdown kinematics and model solutions with best fit parameters.}
\label{fig:equivinert}
\end{figure}

Both ringdown and runout experiments were performed on the cyber-physical system. Because ringdown trajectories are most representative of the expected flag dynamics, ringdown results were used to calculate the damping constants used throughout this work and will be described here. Additional insights from runout testing can be found in \ref{dtasc}. Ringdown experiments involved deflecting the system $\approx 90^{\circ}$, releasing the system, and tracking the system oscillations until motion ceased. In order to fully remove fluid loading, ringdown testing was performed in a quiescent wind tunnel and the flag (1.96$e^{-3} \ kg\cdot m^{2}$) was replaced with a disc of equivalent inertia (1.90$e^{-3} \ kg\cdot m^{2}$), as shown in Figure~\ref{fig:equivinert}a. Aerodynamic loads on the disc during ringdown are negligibly small. The cyber-physical damping was set to zero to retain the physical damping exclusively.

Damping constants were estimated by comparing the experimental ringdown response to theoretical responses obtained by solving Equation ~\ref{Eq1} for matching initial conditions, stiffness and inertia constants, and a range of $b_{1}$ and $b_{2}$ damping combinations. Fit scalar values were generated for each $b_{1}$ and $b_{2}$ combination by calculating the difference in amplitude between theoretical and experimental oscillatory peaks, taking their absolute values, and summing across the entire ringdown time history. The resultant damping combination ($b_{1}$, $b_{2}$) with the lowest averaged fit scalar value corresponds to the most accurate physical damping estimate. Notably, no emphasis was placed on oscillation frequency because system inertia and stiffness values were defined by other methods. Multiple trials were performed for each stiffness configuration and fit scalar values were averaged across trials. 

An example plot for this fitting approach can be found in Figure~\ref{fig:equivinert}b. This sample corresponds to an electromechanical configuration of $K_{\theta} = 1.53 \ Nm \cdot \ rad^{-1}$. In this sample condition, the estimated damping model is $b_{1p} \approx 0.0027$ $Nm \ s \cdot rad^{-1}$ and $b_{2p} \approx 0.045 \ Nm$. The measured ringdown response is compared to the model response with those parameters in Figure \ref{fig:equivinert}c, showing excellent agreement. In addition to identifying damping constants, this characterization exercise also serves to verify the need for both linear proportional and Coulomb terms to adequately represent the rigid inverted flag's physical damping. 

\subsubsection{Effect of Control Loop on Damping}\label{ressy}

\begin{figure}
\centering
\makebox[\textwidth]{
\includegraphics[scale=0.85]{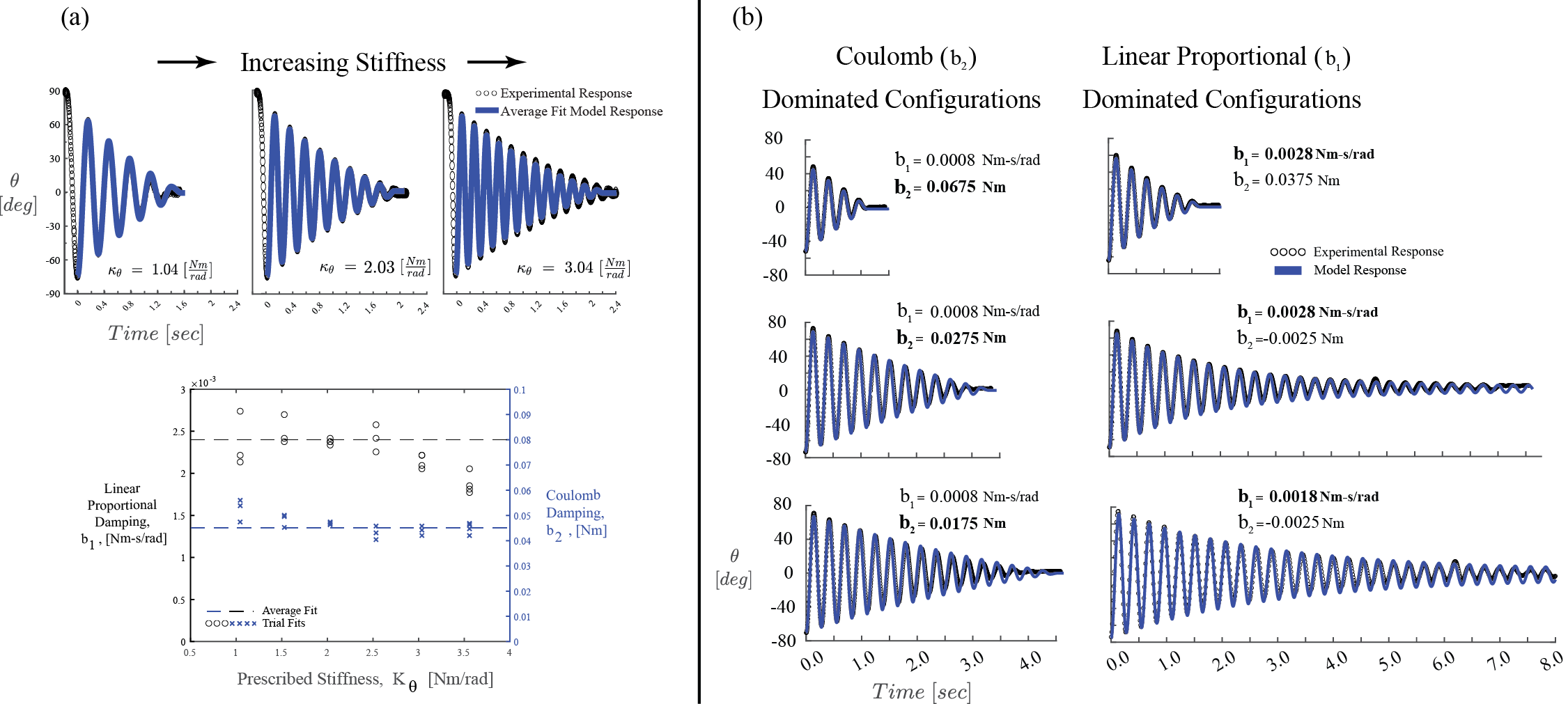}
}
\caption{Ringdown responses overlaid on theoretical model solutions. Stiffness-focused investigations (a) show stationary Coulomb damping levels across system configurations and reduced linear proportional damping levels at higher system stiffnesses. Damping-focused investigations (b) show the experimental setup's ability to manipulate Coulomb and linear proportional damping levels, independently.}
\label{fig:Damps}
\end{figure}

A portion of the physical damping measured above is generated in the servomotor that provides the cyber-physical torque. As a result, physical damping can be dependent on the control loop configuration and torque set point. In order to quantify the variability of the physical damping with servomotor settings, ringdown experiments were repeated for a range of cyber-physical stiffness values. The physical damping coefficients $b_{1p}$ and $b_{2p}$  recovered from these ringdown tests are shown in Figure \ref{fig:Damps}a, with the dashed line representing the average values of $b_{1p}= 0.0024$  $Nm \ s \cdot rad^{-1}$ and $b_{2p} = 0.045 \ Nm$. A small decrease in the damping constants is observed with increasing cyber-physical stiffness, particularly for $b_{1p}$. As a result, if using a single averaged physical damping constant value, the model tends to over-predict damping at higher-stiffness configurations and under-predict damping at lower-stiffness configurations. While these deviations are small and using a single average value for each physical damping constant can be a reasonable approximation, physical damping levels can be characterized for each spring configuration before testing if higher accuracy is desired, allowing for correction of control-loop damping effects. This was the procedure followed for flow-excited experiments. 

\subsubsection{Damping Control} \label{rassy}

The ringdown tests above, performed to quantify physical damping, were performed with no added cyber-physical damping. To validate the damping portion of the cyber-physical setup, additional ringdown experiments were performed over a range of cyber-physical damping configurations. The control loop was configured to a single stiffness value ($K_{\theta} = 1.37 \ Nm \cdot \ rad^{-1}$) and physical damping levels were recovered ($b_{1p}=0.0028$ $Nm \ s \cdot rad^{-1}$ and $b_{2p}=0.037 \ Nm$). Then, cyber-physical damping conditions ($b_{1}$, $b_{2}$) were prescribed by adjusting potentiometers within the tachometer circuitry. Both Coulomb and linear-proportional damping levels can be manipulated independently.

 Experimental ringdown responses are compared to theoretical model trajectories in Figure~\ref{fig:Damps}b for seven damping configurations. Importantly, no fit between experimental and theoretical trajectories was performed here --- the constants used for the theoretical trajectories were those set on the amplifier gain conditions in the cyber-physical system (i.e. they were nominally prescribed). Both trajectories show good agreement. As expected, Coulomb-dominated response amplitudes follow a linear decay rate while linear-proportional dominated amplitudes follow an exponential decay rate. While some discrepancies between experimental and theoretical model responses are noticeable in low-damping configurations, these inconsistencies are likely a result of small inaccuracies in the modeling of physical friction. Overall, the damping ringdown experiments demonstrate the cyber-physical setup's ability to augment Coulomb and linear-proportional damping levels accurately and independently.

\section{Case study: the inverted flag} \label{sec5}

Up to this point, the cyber-physical system's performance has been validated in the absence of fluid loading. However, demonstrating the system's ability to replicate real, flow-excited responses requires platform validation in a flow-excited configuration. The rigid inverted flag configuration, where the flow impinges on a cantilevered plate's free end (Figure ~\ref{fig:Cybarch}a), was used as an aeroelastic case study. The rigid inverted flag exhibits a wide range of instabilities and behaviors, allowing to showcase the setup's effectiveness in reproducing a diverse set of complex flow-excited responses. 

\begin{figure}
\centering
\makebox[\textwidth]{
\includegraphics[scale=0.5]{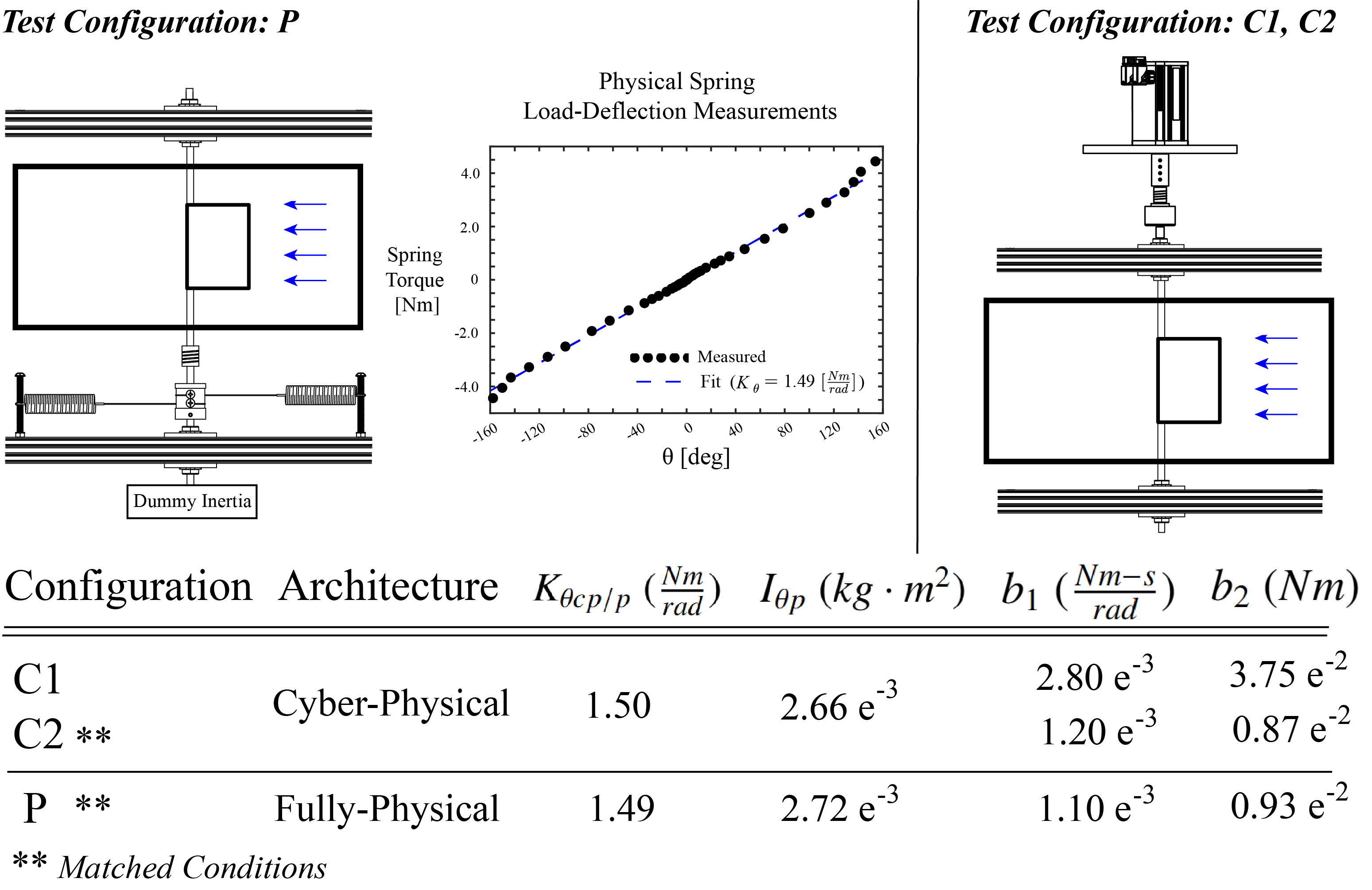}
}
\caption{Flow-excited experimental configurations including physical setups (top-left) and cyber-physical setups (top-right). The table documents structural mechanical properties for the three flow-excited test conditions.}
\label{fig:ffcp}
\end{figure}

In the fully-physical setup the servo header was disconnected from the system and a torsional spring subassembly was installed below the wind tunnel. Fully-physical and cyber-physical aeroelastic configurations are shown in Figure ~\ref{fig:ffcp}. The physical torsional spring consists of a spool that pulls on two equal and opposite linear springs. For the physical system, mechanical properties cannot be manipulated, but they can be measured. Physical setup stiffness was measured in two ways: (i) by matching ringdown peak frequencies between experimental and model ringdown responses and (ii) by measuring the deflection for a set of static loads. Both produced similar results. The load-deflection curve of the physical spring is shown in Figure ~\ref{fig:ffcp}. The spring behaves linearly up to deflections of $\pm140^{\circ}$. Damping was measured by matching ringdown amplitudes, following the same methodology used for the cyber-physical setup detailed above ($\S$\ref{meth}).

Flow-excited flag responses were obtained for three distinct system configurations detailed in Figure ~\ref{fig:ffcp}. Configuration $P$ is the fully-physical setup. The corresponding spring, damping and inertia constants recovered through ring-down characterization are shown in Figure ~\ref{fig:ffcp}. Configuration $C_1$ is a naive cyber-physical configuration, where the spring constant is set to match that of the fully-physical system, but the damping is not modified (i.e. the cyber-physical damping constants are set to zero). Due to the significant damping produced by the servomotor hardware, physical damping is higher in the cyber-physical setup than in the fully-physical system, and as a result the overall damping for the naive cyber-physical configuration $C_1$ is higher than that of the fully-physical system (configuration $P$). In order to perform a like-to-like comparison with the physical system, a second, fully-matched cyber-physical configuration, configuration $C_2$, was used. In this configuration, the spring constant was set to match that of the fully-physical setup. In order to also match damping, the cyber-physical damping constants were set to negative values such that the overall damping constants (combination of physical and cyber-physical) matched the damping of the fully-physical system.  

\begin{figure}
\centering
\includegraphics[scale=0.25]{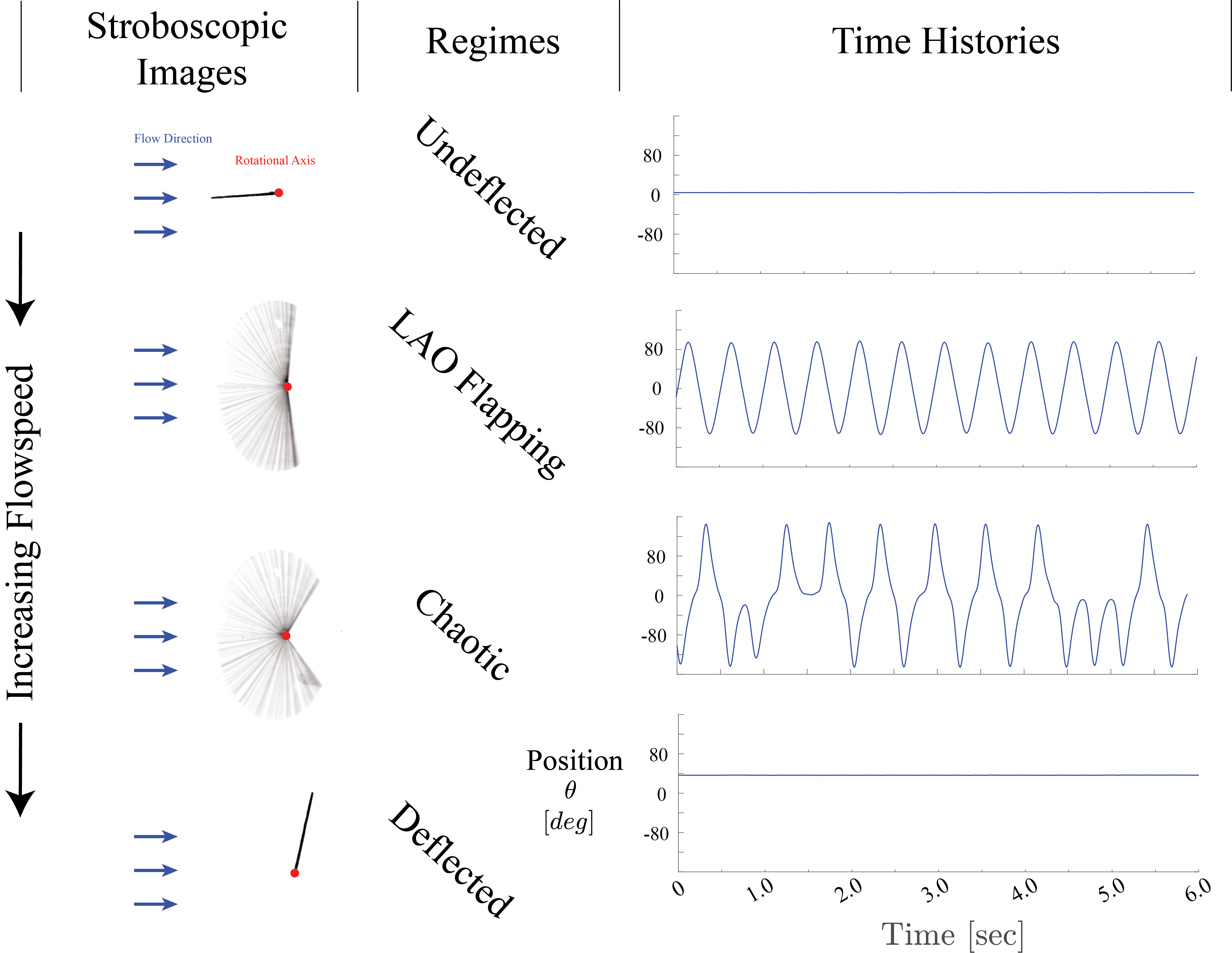}
\vspace{0.1cm}
\caption{Visual depiction of the four rigid inverted flag aeroelastic regimes: undeflected, large-amplitude flapping, chaotic, and deflected. Stroboscopic imaging of the four regimes is shown on the left and representative time history responses are shown on the right.}
\label{fig:strobrig}
\end{figure}

Inverted flag responses are known to exhibit well-defined hysteretic transitions. To capture these effects, the tests were performed by incrementally increasing the wind tunnel flow speed from low to high and subsequently decreasing it from high to low. Kinematic data was collected at discrete flow speed setpoints. Maximum and minimum deflections, response frequencies, and phase-plane trajectories were extracted.

\subsection{Results}
\subsubsection{Stability and Regimes}

\begin{figure}
\centering
\includegraphics[scale=0.3]{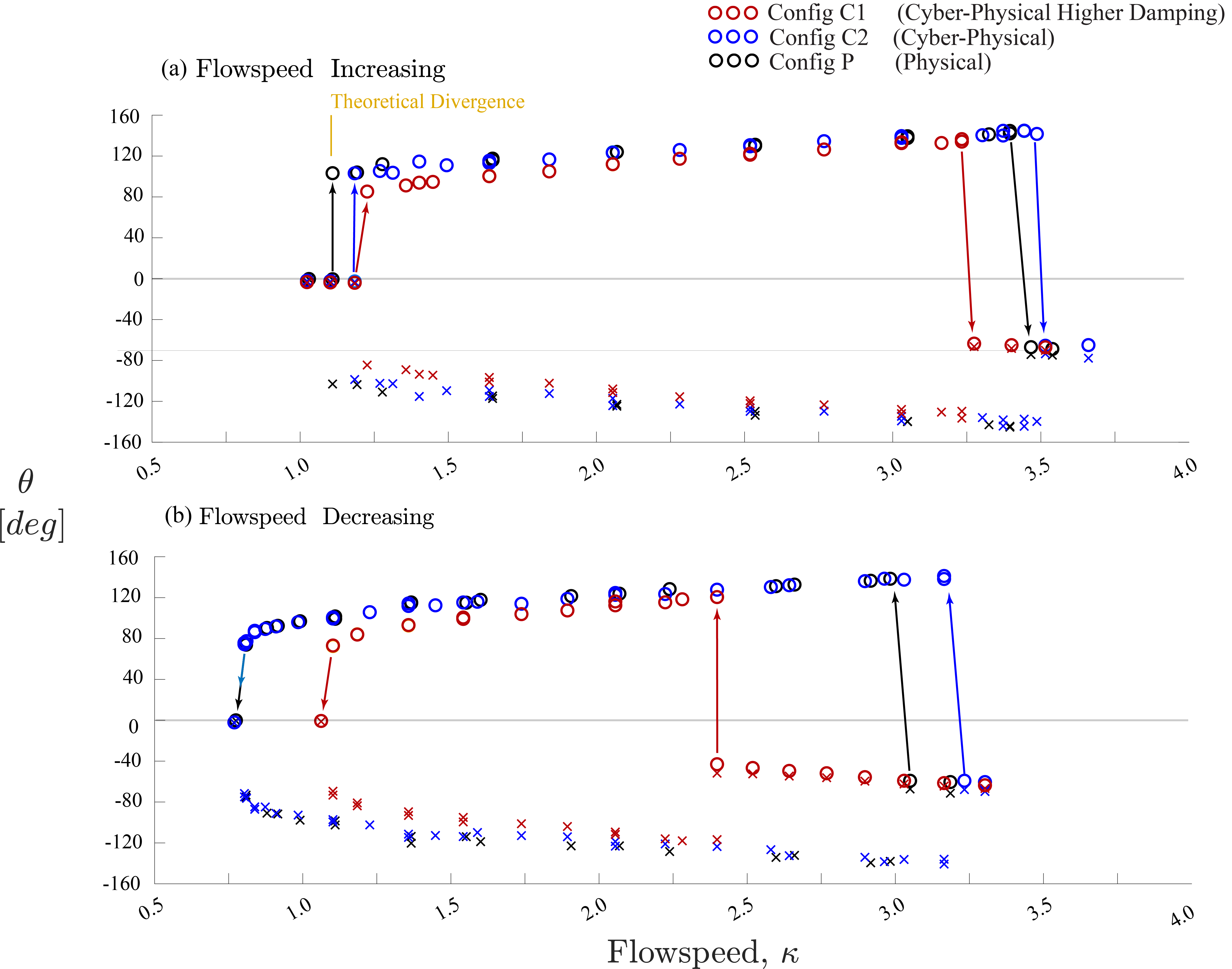}
\caption{Rigid inverted flag bifurcation diagrams for flow speed increasing (a) and decreasing (b) test conditions. Maximum ($ \circ $) and Minimum ($ \times $) system positions are provided at each flow speed test condition.}
\label{fig:tiptotip}
\end{figure}

All three rigid inverted flag configurations display the same four aeroelastic regimes, which also match those previously reported for flexible inverted flags: undeflected, large-amplitude flapping, chaotic, and deflected, in order of increasing non-dimensional flow speed, $\kappa$. Characteristic time histories of the deflection angle for each of the four regimes are provided in Figure~\ref{fig:strobrig}. Bifurcation diagrams for the three test configurations are shown in Figure~\ref{fig:tiptotip}. The circular and cross markers represent maximum and minimum system deflections, respectively, measured over an extended time history at each flow speed setpoint.

In the ramping-up condition all configurations begin in the undeflected regime and transition to large-amplitude flapping at flow speeds $\kappa$ $\approx$ $1.2$. Transition from undeflected to flapping regimes is a direct result of flag divergence, a static instability. A theoretical divergence threshold ($\kappa$ $\approx$ $1.10$) can be calculated analytically (see $\S$~\ref{divsen}) and  is shown in Figure~\ref{fig:tiptotip}. Flag divergence is dependent on stiffness and quasi-steady aerodynamic loads, and independent of inertia or damping. As a result, all three test cases should transition at the same flow speed. As is visible in Figure \ref{fig:tiptotip}, all systems transition within a narrow range of reduced flow speeds ($\kappa$ $\approx1.1$ to $1.2$) and this range agrees well with the theoretical value, demonstrating the cyber-physical system's ability to replicate static instabilities.

Once divergence occurs, all configurations remain in the large-amplitude flapping regime, with periodic dimensional amplitudes ranging from $\pm85^{\circ}$ to $\pm145^{\circ}$. The naive cyber-physical system (configuration $C_1$), which has higher damping, transitions to deflected at $\kappa$ $\approx$ $3.25$. The fully matched physical and cyber-physical configurations transition at $\kappa$ $\approx$ $3.5$. All three configurations exhibit chaotic behavior at the transition from flapping to deflected regimes. Adding damping to systems exhibiting VIV and other flow-induced excitations is known to produce variations in critical velocities that narrow the excitation regime  (\cite{bib13}, \cite{bib14}). Thus, as expected, the range of reduced flow speeds where excitation occurs is narrowed for the higher-damped system configuration. This is particularly evident in the ramping-down condition, which shows significant hysteretic effects at the deflected to flapping and flapping to undeflected transitions. The fully matched physical and cyber-physical configurations show good agreement even for the ramping down test, with small differences in the deflected to flapping transition being most likely caused by the bistable nature of the flag in the regions around the transition.

\subsubsection{\textit{Flapping Amplitudes, Frequencies, and Phase-Space Portraits}} \label{ResF}

\begin{figure}
\makebox[\textwidth]{
\includegraphics[scale=0.25]{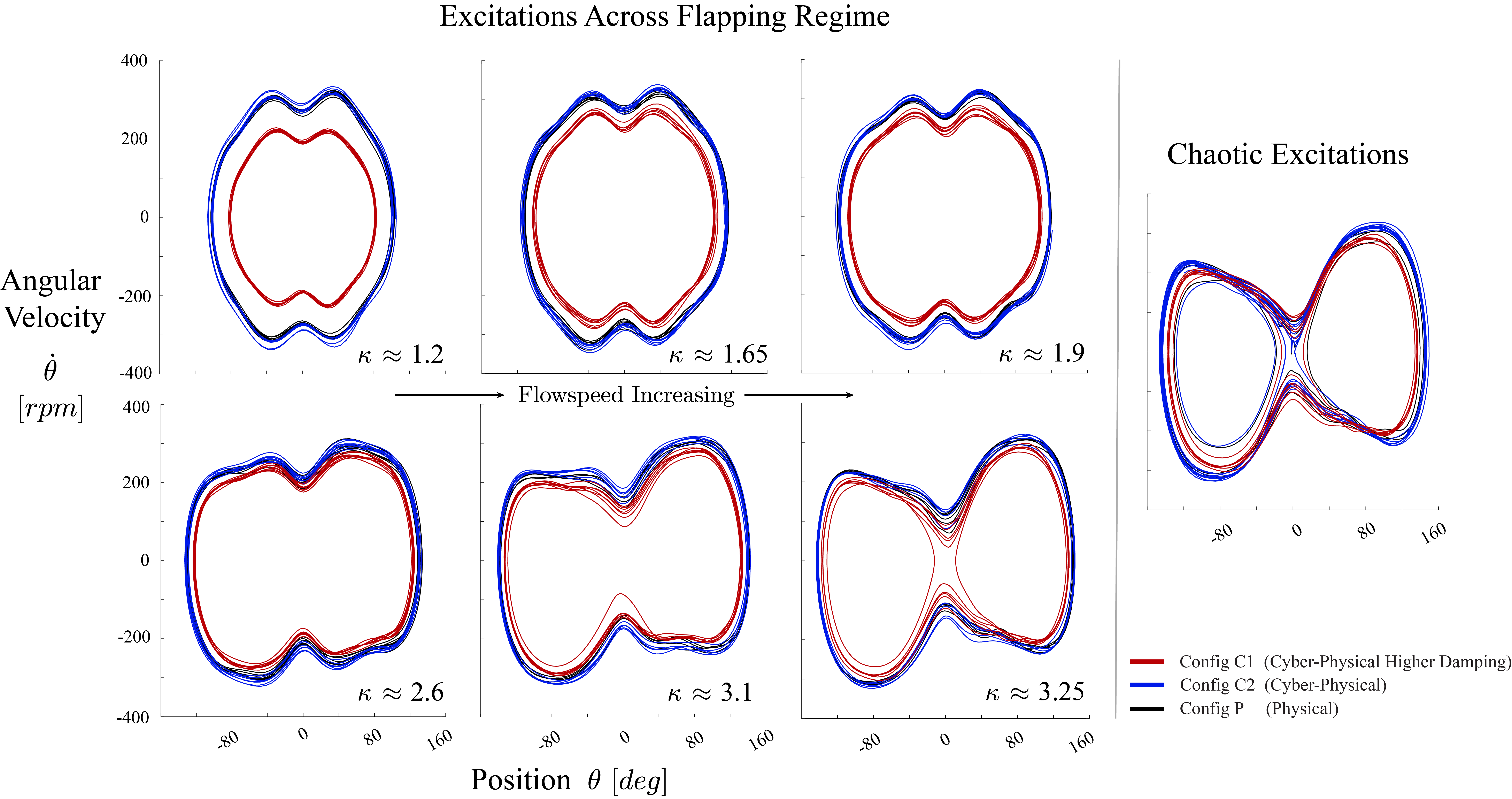}
}
\caption{($\theta,\dot{\theta}$) Large-amplitude flapping phase plane portraits showing agreement between cyber-physical and physical experimental architectures. Agreement is maintained over the entire flapping regime.}
\label{fig:phasea}
\end{figure}

Oscillation amplitudes throughout the flapping regime are visible in Figure~\ref{fig:tiptotip}. Phase-space portraits of the dynamics for select flow speeds are shown in Figure \ref{fig:phasea}. The fully-physical and matched cyber-physical configurations maintain identical phase plane portraits over the entire large-amplitude flapping regime. The higher-damped naive cyber-physical configuration displays a similar portrait shape but with reduced amplitude. The decrease in amplitude is particularly marked for the lower values of dimensionless flow speed, $\kappa$. While the amplitude approaches that of the physical system at higher flow speeds, transition, with its associated chaotic behavior, is triggered earlier in the higher-damped configuration.

 Response frequencies are reported in two nondimensional forms (Equation~\ref{Eq8}). The first scheme normalizes the dominant system response frequency, $f$, by the undamped structural natural frequency, $f_{n}$. The second scheme is a Strouhal number where vortex shedding frequency, $f_{vs}$, is normalized by a convective timescale ($\frac{U}{A}$). Free stream velocity and projected frontal area correspond to $U$ and $A$, respectively. For the purpose of calculating Strouhal numbers it is assumed that vortex shedding frequency is equivalent to the dominant system response frequency (i.e. $f_{vs}$ $\approx$ $f$). The two normalization schemes are selected because Strouhal number and $\frac{f}{f_{n}}$ presented in tandem can help identify the "lock-in" phenomenon associated with systems displaying VIV.

\begin{equation}
\frac{f}{f_{n}} \quad \textrm{and} \quad \textit{St} \, =  \, \frac{f_{vs}A}{U}     
\label{Eq8}
\end{equation}

\begin{equation}
f_{n} \, =  \, \frac{1}{2\pi} \sqrt{ \frac{K_{\theta}}{I_{\theta}}} \quad \textrm{and} \quad \textit{A} \, =  \, L \, (\sin{\theta_{max}}-\sin{\theta_{min}})
\label{Eq9}
\end{equation}

\begin{figure}
\centering
\includegraphics[scale=0.30]{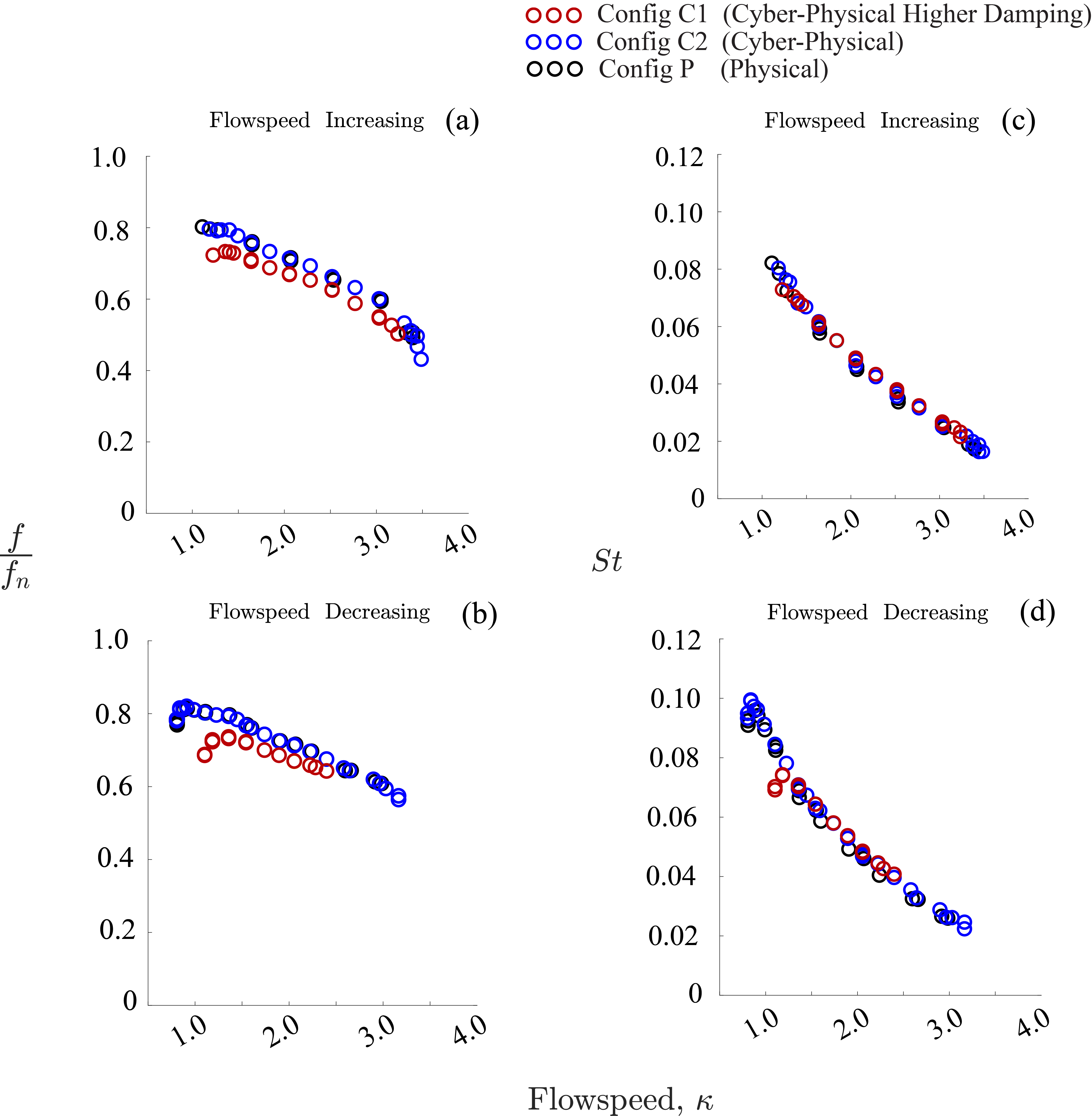}
\caption{Frequency data spanning the large-amplitude flapping regime for all inverted flag test configurations. Frequencies provided in two nondimensional forms: $\frac{f}{f_{n}}$ and St. }
\label{fig:freqkap}
\end{figure}

 Frequency data collected for the large-amplitude flapping regime is provided in Figure~\ref{fig:freqkap}. Strouhal numbers show an inverse relationship with flow speed as expected for VIV in high mass-damping cases. However, the Strouhal values are lower than expected for traditional VIV. For flat plates at sufficient angles of attack ($>10 ^\circ$) the expected Strouhal number indicative of VIV should be around 0.16 \citep{bib11}. Strouhal numbers shown in Figure~\ref{fig:freqkap}(c,d) imply that if the system is exhibiting "lock-on" phenomenon it is likely resulting in a modified vortex shedding pattern with respect to the wake generated by a static plate. Although not performed in this effort, flow visualization techniques could help support heavy flag non-traditional VIV claims made by \cite{bib4}. 

Oscillation frequencies normalized by structural natural frequency, $f_{n}$, are provided in Figure~\ref{fig:freqkap}(a,b). The normalized frequencies begin at $\approx 0.8$ and end at $\approx 0.5$. Decreasing oscillation frequency with increasing flow speed is characteristic of lock-on in heavy fluid loading. Normalized frequencies show excellent agreement for matched physical and cyber-physical systems, while the naive cyber-physical system exhibits reduced oscillation frequency. Despite this, all three systems show collapsing Strouhal numbers, indicative of lock-on in all three systems.

\subsubsection{\textit{Chaotic Dynamics}} \label{Choi}

The demonstration of the cyber-physical system's ability to replicate chaotic, non-sinusoidal, flow-excited responses is of particular importance because chaotic behaviors require two-way coupled fluid and structural mechanics that cannot be modeled using prescribed motion experiments. The rigid inverted flag displayed chaotic behavior over a limited range of flow speeds between flapping and deflected states. All three test case configurations displayed these chaotic responses --- the physical and matching cyber-physical configurations at $\kappa \approx$ $3.4$ and $\kappa \approx$ $3.45$, respectively, and the higher-damped test case at $\kappa \approx$ $3.25$. Phase plane portraits for the three test case configurations are shown in Figure~\ref{fig:phasea}. The portraits contain both the periodic orbit of the large-amplitude flapping regime and the periodic orbit of the deflected regime, both of which are mildly unstable. The physical and matched cyber-physical configurations' portraits almost fully overlap, while the portrait of the naive cyber-physical system sees lower amplitudes in the large-amplitude flapping orbit.

\subsection{\textit{System Performance}} \label{CPSP}

Overall, the naive cyber-physical configuration, which matches the physical system's spring constant but does not introduce any cyber-physical modifications to damping, shows the same qualitative behavior as the physical system, but is unable to quantitatively reproduce the critical flow speeds, phase portraits, and amplitude and frequency of flapping. This is due to the increase in damping introduced by the addition of cyber-physical hardware (e.g. servomotor) with respect to the fully-physical system. In order to fully replicate the dynamics, the results show that a negative cyber-physical damping can be effectively used to compensate for the increased physical damping from the cyber-physical hardware. The cyber-physical configuration that uses this approach, matching total spring and damping constants to those of the physical system, shows excellent quantitative agreement with the physical system. Critical flow speeds, phase portraits, and amplitudes and frequencies of flapping are virtually indistinguishable between both, demonstrating the cyber-physical system's ability to replicate real-world, physical dynamics.

\subsection{\textit{Comparison to Numerical Results}} \label{Numcount}

To date, the rigid inverted flag system has only been studied numerically \citep{bib4}. The results have never been validated experimentally. Thus, a brief comparison of numerical simulations and our experimental results is performed here. The main similarities and differences are the following:

\begin{enumerate}

    \item \textit{Qualitative behavior}: The numerical work strongly linked behaviors between the rigid and flexible inverted flag systems, demonstrating that excitation mechanisms do not rely on the presence of multiple structural degrees of freedom. Our higher Reynolds number experimental effort supports this finding.

    \item \textit{Chaos}: All numerically analyzed rigid inverted flag configurations showed broad spans of chaotic dynamics resulting from a diverse set of physical phenomena. This experimental effort showed chaotic dynamics over a limited range of flow speeds at the flapping-deflected transition only. The lack of additional experimental chaotic dynamics is most likely a result of the presence of structural damping in the experiments, which is neglected in the numerical simulations, as well as mass ratio differences and broken symmetry in the experiments. 

     \item \textit{Asymmetric Mode}: The referenced numerical effort shows the existence of both stable asymmetric and symmetric flapping modes for the heavy flag system configuration. Experimental phase portraits recovered for $\kappa \approx 3.1$ flow condition resemble symmetric mode kinematics documented in the numerical effort, but this experimental effort showed no signs of asymmetric flapping. 

    \item \textit{Flapping Amplitudes}: The heaviest flag in the numerical study, closest to our experimental flag, shows flapping amplitudes ranging from $\pm 85^{\circ}$ to $\pm 105^{\circ}$ over a reduced flow speed range of $\kappa \approx 0.7$ to $1.9$. This experimental effort produces much larger flapping amplitudes ranging from  $\pm 100^{\circ}$ to $\pm 145^{\circ}$ over a wider reduced flow speed range of $\kappa \approx 1.1$ to $3.5$.  

    \item \textit{Flapping Ranges}: For flexible flags, it is well-known that the ratio of the highest flapping reduced flow speed ($\kappa_{upper}$) and the critical divergence reduced flow speed ($\kappa_{div}$) stays remarkably constant \cite{Fan2019}. The heavy flag numerical and experimental efforts show  $\kappa_{upper} / \kappa_{div}$ ratios of 4.5 and 3.2, respectively. This small difference is consistent with finite aspect ratio effects. 
          
\end{enumerate}

\subsection{\textit{Flow-Excited Database}} \label{Database}

\begin{figure}[h]
\makebox[\textwidth]{
\includegraphics[scale=0.65]{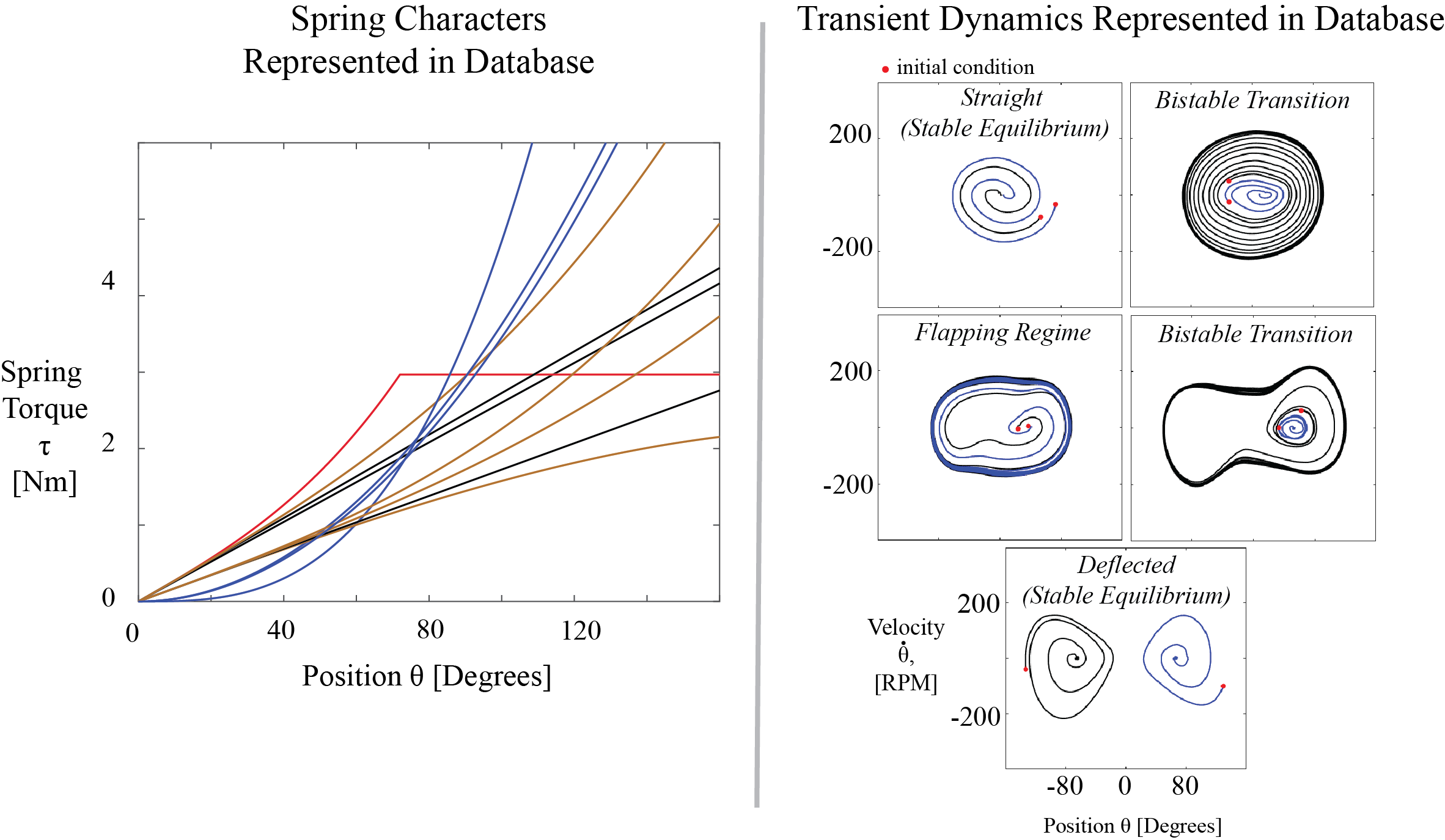}
}
\caption{Database summary. All database spring conditions are provided on the left. An assortment of transient flow-excited responses is provided on the right. }
\label{fig:database}
\end{figure}

The cyber-physical experimental platform developed throughout this work makes it possible to tune the structural properties of the rigid inverted flag's torsional degree of freedom in software. In addition to setting spring and damping constants, the setup allows for the implementation of non-linear springs by defining a custom torque-deflection curve (see Figure \ref{fig:database}). In hardware, such non-linear properties can be achieved through the use of machined springs, but cost and time constraints preclude large parametric studies with physical springs. Thus, the cyber-physical setup opens the door to a wide array of studies on nonlinear fluid-structure interaction, structural optimization and data-driven reduced order modeling of non-linear structures. In this direction, the cyber-physical setup was leveraged to experimentally explore the rigid inverted flag's flow-excited responses for a broad and complex parametric space spanning many nonlinear spring designs and damping constants. A repository with the resulting data has been made publicly available to support the scientific community's efforts on data-driven modeling and optimization of non-linear fluid-structure interactions. The dataset includes 1106 time histories for a wide array of spring configurations, damping constants and flow speeds, including 299 transient time histories showing the system’s response to a moderate perturbation. As shown in Figure~\ref{fig:database}, these transient responses capture important nonlinear characteristics, including unstable fixed points and limit cycles, that are key to accurate modeling.

\section{Conclusions}\label{conc}

This work has developed a cyber-physical platform to investigate the fluid-structure interactions of elastically mounted pitching plates in air flows at moderate, application-relevant Reynolds numbers. The forcing-based platform was shown to accurately replicate the large-amplitude flow-excited responses of the inverted flag configuration case study. Our infrastructure allows for efficient exploration of wide parameter spaces without requiring time-consuming hardware modifications or intensive computational simulations. This work facilitates future optimization and data-driven modeling efforts by providing a large open-source database of flow-excited system responses for a wide range of linear and non-linear structural stiffness and damping conditions.

Preliminary system identification and validation efforts were conducted through ringdown experiments directly compared with a theoretical framework, demonstrating the platform's ability to accurately prescribe structural properties across a broad range of stiffness and damping conditions. The primary contribution, however, is the validation of the cyber-physical platform in flow-excited conditions. In the literature, flow-excited validation efforts on cyber-physical systems are limited to matching response amplitudes and frequencies to historical datasets. Here, an equivalent fully-physical system was built to compare system excitations down to the resolution of phase-plane portraits with matched hysteretic transitions. Notably, the platform accurately reproduces both static and dynamic aeroelastic instabilities, as well as complex non-sinusoidal chaotic responses. Some of these behaviors had never been reproduced by a cyber-physical system before.

Finally, the rigid inverted flag aeroelastic configuration investigated here is of particular interest for energy harvesting applications. While flexible inverted flag energy harvesters require fatigue-sensitive piezoelectric materials, rigid flags are compatible with robust and efficient electromechanical generators. Despite this apparent advantage, past energy harvesting investigations have primarily focused on the flexible inverted flag. This work provides the first experimental dataset as well as new insights on the rigid inverted flag aeroelastic configuration. 

\section*{Acknowledgements}
This work was supported by a Minta Martin Award and a Grand Challenges Grant from the University of Maryland. Additionally, the authors would like to thank Mr. Majid Aroom, whose design and fabrication support was an invaluable contribution to the success of this effort.

\appendix

\section{Divergence Instability} \label{divsen}

To analytically calculate the divergence flow speed and better detail the problematic relationship between static instabilities and cyber-physical implementations, we introduce a simplified system model in Equation~\ref{simp}. This model is representative of the system displayed in Figure~\ref{fig:Cybarch}a at low deflection angles where the flow remains attached.  The model includes a single-degree-of-freedom (SDOF) oscillator coupled with quasi-steady aerodynamic loading. Fluid loading assumes symmetric plate geometry and a $\frac{3}{4}$ chord center of pressure (COP). Damping terms are not included because divergence is a static instability and thus insensitive to damping.  

\begin{equation}
I_{\theta p}\ddot{\theta}+\left\{K_{\theta cp}-\frac{3qcA}{4}\frac{dC_{L}}{d\theta}_{\theta=\alpha_{\circ}}\right\}\theta= 0
\label{simp}
\vspace{0.15cm}
\end{equation}

Structural properties include flag inertia ($I_{\theta p}$) and torsional spring stiffness ($K_{\theta cp}$). Aerodynamic properties include chord length (c), surface area (A), dynamic pressure (q), and lift coefficient ($C_{L}$). Prandtl's classical lifting-line theory (\cite{bib15}) defines lift-curve slope, $\frac{dC_{L}}{d\theta}$, for finite aspect ratio wings in Equation~\ref{lifline}. The lift efficiency factor, $\tau$, typically ranges between 0.05 and 0.25. In this effort, the factor is assumed as zero. The local section lift curve slope, $a_{o}$, can be approximated from thin airfoil theory as $2\pi$. 

\begin{equation}
\frac{dC_{L}}{d\theta} \approx \frac{a_{o}}{1+\frac{a_{o}}{\pi AR}(1+\tau)}
\label{lifline}
\vspace{0.15cm}
\end{equation}

Flag divergence occurs when the bracketed term acting on $\theta$ in Equation~\ref{simp} becomes negative. This happens when the destabilizing aerodynamic load exceeds the stabilizing structural load. Analytically this aeroelastic instability is easily obtained and is displayed in Figure \ref{fig:tiptotip}. Replicating this phenomenon in cyber-physical experiments requires specialized knowledge of hardware construction. Servomotor cogging introduces non-negligible, non-correctable, forces attributed to magnet-stator interaction. Cogging causes the $K_{\theta cp}$ constant to become nonlinearly dependent on $\theta$. Inverted flag dynamic responses are intimately tied to its unstable trivial fixed point which gets significantly affected by cogging forces. The current cyber-physical implementation is built with a slotless servomotor which removes cogging forces altogether. 

Higher-order effects causing divergence issues in cyber-physical setups include bearing-related positional tendencies and system-level friction. Bearing interfaces were aligned by "feel" minimizing unloaded system positional tendencies. However, system-level friction was significant enough to impact divergence. To mitigate friction an initial perturbation ($\approx1$-$3^{\circ}$) was imposed on the flag at pre-divergence flow speeds. This imposed perturbation increased the magnitude of fluid loads at the pre-divergence test conditions. The artificial perturbation should be well within the linearized regime of the local lift-curve slope and below the angle at which bluff body vortex shedding is expected. 

\section{Runout testing} \label{dtasc}

\begin{figure}
\centering
\makebox[\textwidth]{
\includegraphics[scale=0.25]{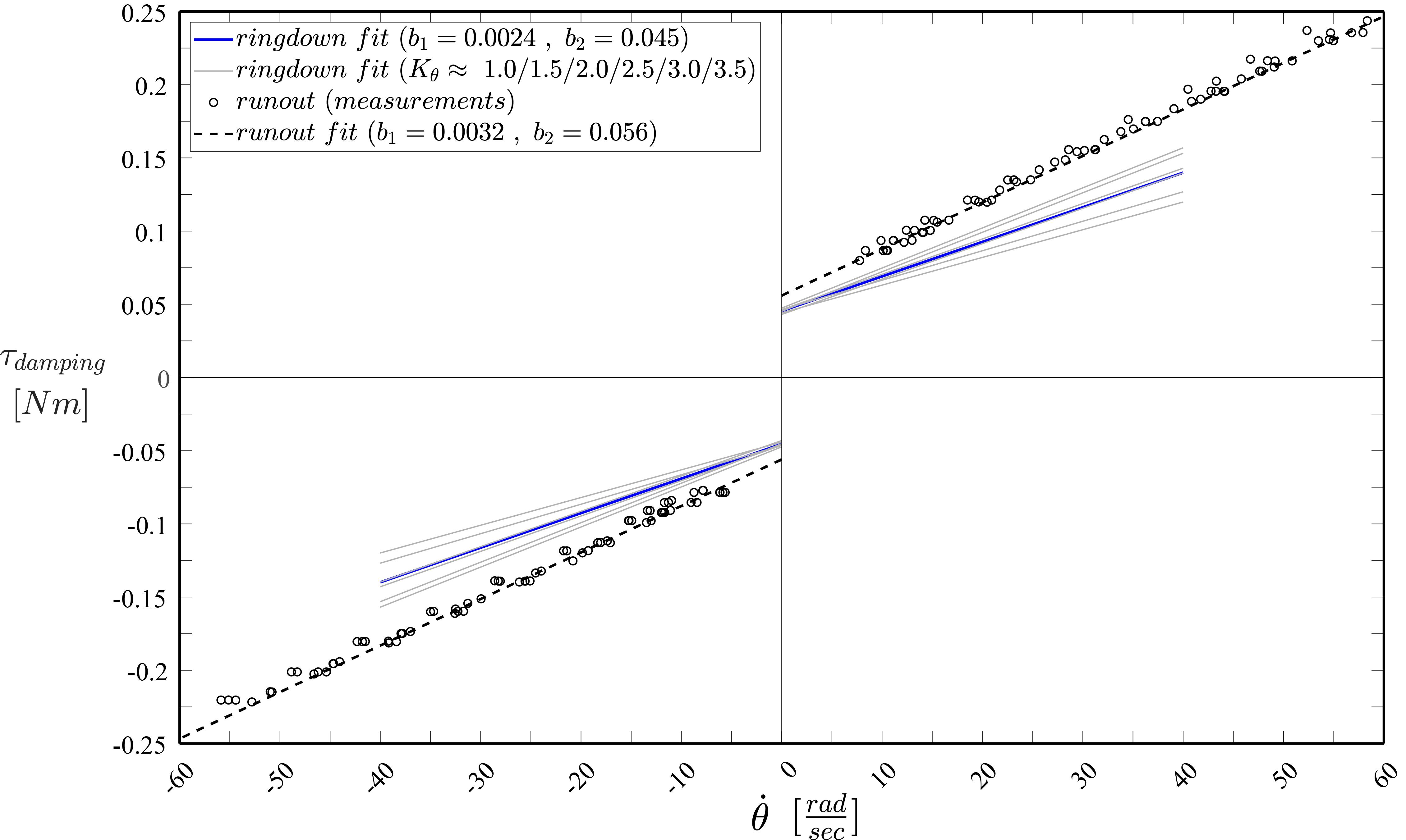}
}
\caption{Torque-speed curves recovered from both runout and ringdown experiments. Both techniques produce similar Coulomb damping levels. Ringdown experiments produce lower linear proportional damping levels.}
\label{fig:fricers}
\end{figure}

While the majority of damping identification efforts focused on ringdown experiments, there are alternate methods of obtaining damping estimates. Runout testing can be used to estimate system friction. It involves applying a constant external torque on the system shaft, allowing the system to accelerate to a steady condition, and measuring the angular velocity. This technique yields torque speed curves for the system under continuous rotation, and is particularly helpful in validating the system damping model. Runout data and theoretically derived torque-speed curves are shown in Figure~\ref{fig:fricers}. Ringdown-derived damping models are solid blue and gray lines. Runout data is shown as black circular markers.

Runout data collapses on a linear trend with a non-zero y-intercept. This supports the combined linear-proportional and Coulomb-type damping model proposed in Equation~\ref{Eq1}. As expected, stiffness-specific damping models collapse on a common y-intercept value and follow progressively reduced damping curve slopes as system stiffness increases. The source of discrepancy between ringdown and runout damping levels is unclear, but may be attributed to increased temperatures during runout testing due to the long-duration continuous rotations of runout tests, while ringdown tests were performed with short-duration transient oscillations. The discrepancy highlights the need to perform system identification for kinematics that resemble those expected as a result of the flow excitation.

\bibliography{WITBib}
\end{document}